\documentclass[preprint,amsmath,amssymb,floatfix]{revtex4-1}

\usepackage[utf8]{inputenc}
\usepackage[T1]{fontenc}
\usepackage{graphicx}
\usepackage{amsmath,amssymb,bm}
\usepackage{booktabs}
\usepackage{multirow}
\usepackage{color}
\usepackage{hyperref}
\usepackage{float}
\usepackage{microtype}
\usepackage[normalem]{ulem}
\definecolor{BLUE}{rgb}{0,0,1} % revtex upper-cases section titles
\newcommand{\add}[1]{#1}

\makeatletter
\def\JM@newrefkeys{,ScoreSDE,StochInterp,CampbellCTMC,DiscreteFM,FMguide,LuODE,vanKampen,Gardiner,}
\def\JM@setrefcolor#1{\edef\JM@tmp{\noexpand\in@{,#1,}{\JM@newrefkeys}}\JM@tmp\ifin@\color{blue}\else\normalcolor\fi}
\newcommand{\JMrefcolor}[1]{\JM@setrefcolor{#1}} % called by unsrt_rev.bst after each \bibitem
\makeatother

\hypersetup{
    colorlinks=true,
    linkcolor=blue,
    citecolor=blue,
    urlcolor=blue
}

\begin{document}

\title{\textsf{\add{Not How Much, but Where: A Jump-Process Theory of Probability Redistribution and Convergence in Generative Models}}}

\author{Nagesh B E}
\email{nageshbe@tifrh.res.in}
\affiliation{Tata Institute of Fundamental Research, 36/P, Gopanpally Village, Serilingampally Mandal, Ranga Reddy District, Hyderabad 500046, Telangana, India}

\author{Jagannath Mondal}
\email{jmondal@tifrh.res.in}
\affiliation{Tata Institute of Fundamental Research, 36/P, Gopanpally Village, Serilingampally Mandal, Ranga Reddy District, Hyderabad 500046, Telangana, India}

\date{\today}

\begin{abstract}
\add{Diffusion, flow-matching, transition-matching and generator-matching models generate images, molecules and protein conformations by gradually transforming noise into data. Each family, however, describes this transformation in its own language (stochastic denoising, continuous transport or discrete transitions), so there is no common way to ask how much probability a model moves during sampling, and whether that movement brings it closer to the target. Here we show that any generative probability path can be represented exactly by an effective jump process, in which probability hops from regions whose density is falling to regions whose density is rising. Requiring only the marginal densities, it yields an exact factorization of the rate of change of the Kullback--Leibler divergence into a redistribution activity, which measures how much probability is moved, and a redistribution effectiveness, which measures whether it is moved in the right direction. Applying the theory to four model families trained on the conformational ensemble of the Trp-cage miniprotein, we find that convergence is controlled by effectiveness rather than activity and, for flow, transition and generator matching, is concentrated in a well-defined window at intermediate-to-late sampling times. The framework provides a model-agnostic diagnostic for comparing generative models and for deciding where sampling effort matters.}

\end{abstract}

\maketitle

\section{Introduction}

Generative models provide a framework for transforming a simple probability distribution into a complex target distribution through a prescribed evolution in probability space. In recent years, diffusion models~\cite{ANDERSON1982,Gen_by_grad_estimation,DDPM,Diff_GAN,ScoreBasedSampling,ScoreSDE} and flow-based generative models~\cite{NF,NODE,RF,FlowMatching,optimalTransportMap} have emerged as two important approaches to this problem. Although they employ different mathematical formulations and training objectives, both describe a progressive transformation of probability distributions over a time interval. Diffusion models construct this transformation through stochastic processes~\cite{StochasticDiffusion}, whereas flow-based models employ time-dependent velocity fields to transport probability mass from an initial distribution towards the target distribution~\cite{RF,FlowMatching}. Despite these differences, both approaches ultimately aim to achieve the same objective: the systematic redistribution of probability mass to reproduce a desired data distribution. More recently, transition matching~\cite{DTM} and generator matching~\cite{GM} have extended this family to general Markov processes, including processes with discrete jumps, and stochastic interpolants have provided a common language for flows and diffusions~\cite{StochInterp}.

The mathematical description of generative models has predominantly focused on the evolution of individual sample trajectories and the resulting marginal probability distributions~\cite{BoltzGen,SBG,EnhanceDiffusionSampling,BioEmu,
pratyush_comparision,Pratyush_ddpm,palashDDPM}. For flow-based models, the evolution of the marginal density is commonly described through a continuity equation, while diffusion models employ stochastic differential equations and their corresponding Fokker--Planck equations~\citep{ANDERSON1982,NF,RF,ScoreSDE,Gardiner}. 

In previous work, we followed the time evolution of the KL divergence and of marginal statistical moments in diffusion and flow models, to characterize how these models approach the target distribution~\cite{Nagesh}. We then extended this analysis to flow models with different interpolation schemes and explained their convergence through the interaction between the velocity field and the score difference~\cite{Nagesh2}.

These descriptions, however, are tied to a particular mechanism: continuous transport for flows, stochastic denoising for diffusion, and discrete transitions for transition and generator matching. There is no common quantity that tells us, for any of these models, \emph{how much} probability is being moved at a given time and \emph{whether} that movement brings the distribution closer to the target. The aim of this work is to provide such a description, one that depends only on the marginal probability path and can therefore be applied to all of these models in the same way.

 Here we provide such a description by borrowing an idea from the kinetics of physical systems: the master equation, which describes how population is exchanged between states through jumps~\cite{vanKampen,Gardiner}. Jump processes have already been used to \emph{construct} generative models, for example continuous-time Markov chain and discrete flow models~\cite{CampbellCTMC,DiscreteFM} and the jump models of generator matching~\cite{GM,FMguide}. We use them instead as an \emph{analysis tool}. At any instant of sampling, some regions of configuration space gain probability and others lose it, and because probability is conserved the two amounts are equal. Splitting the logarithmic time derivative of the density, the temporal score, into its positive and negative parts identifies these destination and source regions, and defines a jump process that moves probability from one to the other. Its master equation reproduces the prescribed density evolution exactly, whatever mechanism the generative model uses to follow it. The jumps are therefore an exact bookkeeping of the flow of probability, not a claim that samples move discontinuously~\cite{jump1,JumpDiff}.

 This representation leads directly to a decomposition of the rate at which the Kullback--Leibler (KL) divergence~\cite{KL} to the target changes,

\begin{equation}
{
\frac{d}{dt}
D_{\mathrm{KL}}(p_t\|p_{\mathrm{data}})
=
-A(t)G(t).
}
\end{equation}
where the redistribution activity $A(t)$ measures how much probability is being moved and the redistribution effectiveness $G(t)$ measures whether it is moved from over-represented to under-represented regions. The decomposition separates two questions that are usually conflated: a model may move a great deal of probability and still converge slowly if it moves it in the wrong direction.

 We apply the same construction to denoising diffusion (DDPM), rectified flow (RF), difference transition matching (DTM) and generator matching (GM)~\cite{DDPM,RF,DTM,GM}, trained on the conformational ensemble of the Trp-cage miniprotein and analyzed through the two-dimensional marginals of its 19 backbone dihedral-angle pairs. Because the analysis needs only the marginal densities, the four models can be compared on exactly the same footing. Our main contributions are:

\begin{enumerate}

    \item An exact jump-process representation of any generative probability path, built from the positive and negative parts of its temporal score, together with the corresponding generator and master equation.

    \item An exact decomposition of the KL convergence rate into redistribution activity and redistribution effectiveness, and its connection to the velocity--score description of continuous transport.

    \item A model-agnostic comparison of four generative model families on a molecular system, which locates when during sampling, and in which coordinates, convergence takes place.
\end{enumerate}

\section{Probability Path Formulation and Continuous Density Evolution}

We first recall how a generative probability path and its marginal density evolve in time (Sec.~II), introduce the temporal score and show that probability conservation forces its probability-weighted mean to vanish. In Sec.~III we use this property to build an effective jump process that reproduces the same density evolution, and from it derive the activity--effectiveness decomposition of the KL divergence.

\subsection{General Probability Path}

We consider a generative model as a process that transforms an initial probability distribution into a prescribed target data distribution over a normalized time interval $t\in[0,1]$. Let the initial random variable be $X_0\sim p_0(x)$ and the target random variable be $X_T\sim p_{\mathrm{data}}(x_T)$, where $p_0$ and $p_{\mathrm{data}}$ denote the corresponding probability densities.

A general probability path can be represented as a sequence of states connected through discrete transitions, evolving from an initial state \(X_0\) to a final state \(X_T\). Each transition describes a jump from \(X_t\) to \(X_{t+1}\), where, here and below, the subscript $t+1$ denotes the next discrete sampling step, i.e.\ time $t+\Delta t$. Thus, the probability path is expressed as

\begin{equation}
\mathbf{X} = \{X_0, X_1, X_2, \ldots, X_T\}.
\label{eq:probability_path}
\end{equation}
\subsection{Marginal Probability Density}

The probability density associated with the random variable \(X_t\) is obtained by marginalizing over the initial and target random variables. Using the Dirac delta representation, we write

\begin{equation}
\label{eq:marginal_density}
p_t(x)=
\iint p_0(z)p_{\mathrm{data}}(x_{\mathrm{data}})
\delta\left(x-a(t)z-b(t)x_{\mathrm{data}}\right)
\,dz\,dx_{\mathrm{data}}.
\end{equation}

Here, the delta function enforces the interpolation constraint defined by the underlying probability path, $X_t=a(t)Z+b(t)X_{\mathrm{data}}$, with a noise sample $Z\sim p_0$ and a data sample $X_{\mathrm{data}}\sim p_{\mathrm{data}}$. The schedule functions satisfy $a(0)=1$, $b(0)=0$ and $a(1)=0$, $b(1)=1$, so that the path starts at the noise distribution and ends at the data distribution. (We write the data sample as $X_{\mathrm{data}}$ to avoid confusion with the initial state $X_0$.) Thus, \(p_t(x)\) describes the marginal probability distribution of configurations at time \(t\).

At the initial and final times, the density satisfies

\begin{equation}
p_{t=0}(x)=p_0(x),
\qquad
p_{t=1}(x)=p_{\mathrm{data}}(x).
\end{equation}

Since both endpoint distributions are normalized, the intermediate density must also satisfy

\begin{equation}
\label{eq:normalization}
\int p_t(x)\,dx=1,
\qquad \forall t\in[0,1].
\end{equation}

The time dependence of \(p_t(x)\) therefore describes the redistribution of probability mass throughout the sampling process. In the discrete-time representation, this redistribution occurs through transitions between successive configurations, \(X_t\) and \(X_{t+1}\).

\subsection{Instantaneous Velocity and Marginal Velocity Field}

The evolution of an individual configuration along a probability path can be characterized by its instantaneous velocity. For a differentiable interpolation, differentiating the interpolation relation with respect to time gives

\begin{equation}
\label{eq:sample_velocity}
V_t=\frac{dX_t}{dt}
=\dot a(t)Z+\dot b(t)X_{\mathrm{data}},
\end{equation}

where the dot denotes differentiation with respect to time.

Although the sample velocity depends on the particular initial and target samples, the evolution of the marginal density is governed by the conditional expectation of this velocity at a given configuration. We therefore define the marginal velocity field as

\begin{equation}
\label{eq:marginal_velocity}
u_t(x)=\mathbb{E}\left[V_t\mid X_t=x\right].
\end{equation}

Substituting Eq.~\eqref{eq:sample_velocity}, we obtain

\begin{equation}
u_t(x)=
\mathbb{E}\left[
\dot a(t)Z+\dot b(t)X_{\mathrm{data}}
\mid X_t=x
\right].
\end{equation}

For generative sampling procedures represented through discrete transitions, the corresponding effective velocity can be interpreted as the displacement between successive configurations over a finite time interval:

\begin{equation}
\label{eq:discrete_velocity}
V_t^{\mathrm{eff}}=
\frac{X_{t+1}-X_t}{\Delta t},
\end{equation}

where \(\Delta t\) denotes the time interval between successive sampling steps.

The corresponding marginal velocity field is then defined through the conditional expectation

\begin{equation}
\label{eq:effective_marginal_velocity}
u_t^{\mathrm{eff}}(x)=
\mathbb{E}\left[
\frac{X_{t+1}-X_t}{\Delta t}
\mid X_t=x
\right].
\end{equation}

This formulation provides an effective description of configuration-space transport induced by the sampling dynamics. While individual transitions describe the movement of configurations, the marginal velocity field captures their average transport at a given configuration. Consequently, the evolution of the probability density can be understood in terms of the collective redistribution of probability mass through successive transitions.

\subsection{Continuity Equation}

The evolution of the marginal probability density under the velocity field $u_t(x)$ is governed by the continuity equation. This equation expresses local probability conservation and relates the temporal variation of the density to the divergence of its probability flux.

The probability flux is defined as

\begin{equation}
J_t(x)=p_t(x)u_t(x).
\end{equation}

Conservation of probability then requires

\begin{equation}
\label{eq:continuity}
\frac{\partial p_t(x)}{\partial t}
+\nabla\cdot\left(p_t(x)u_t(x)\right)=0.
\end{equation}

Expanding the divergence gives

\begin{equation}
\frac{\partial p_t(x)}{\partial t}
=
-p_t(x)\nabla\cdot u_t(x)
-u_t(x)\cdot\nabla p_t(x).
\end{equation}

Dividing by the probability density, wherever $p_t(x)>0$, and using

\begin{equation}
\nabla\log p_t(x)
=
\frac{\nabla p_t(x)}{p_t(x)},
\end{equation}

we obtain

\begin{equation}
\label{eq:log_density_evolution}
\frac{\partial}{\partial t}\log p_t(x)
=
-\nabla\cdot u_t(x)
-u_t(x)\cdot\nabla\log p_t(x).
\end{equation}

Equation~\eqref{eq:log_density_evolution} describes the local temporal variation of the logarithmic probability density in terms of the marginal velocity field and its spatial variation.

\subsection{Temporal Score and Probability Conservation}

To characterize the temporal evolution of the probability density independently of its spatial representation, we introduce the temporal score

\begin{equation}
\label{eq:temporal_score}
s_t(x)=\frac{\partial}{\partial t}\log p_t(x).
\end{equation}

Combining Eqs.~\eqref{eq:log_density_evolution} and \eqref{eq:temporal_score}, the temporal score can be expressed in terms of the marginal velocity field as

\begin{equation}
\label{eq:score_velocity}
s_t(x)=
-\nabla\cdot u_t(x)
-u_t(x)\cdot\nabla\log p_t(x).
\end{equation}

Using the definition of the temporal score, the density evolution can be written in the compact form

\begin{equation}
\label{eq:density_score}
{
\frac{\partial p_t(x)}{\partial t}
=
p_t(x)s_t(x).
}
\end{equation}

This expression provides a local description of probability redistribution. Specifically, regions where $s_t(x)>0$ experience an increase in probability density, whereas regions where $s_t(x)<0$ experience a decrease in probability density.

However, these local increases and decreases cannot occur independently because the total probability must remain conserved. Differentiating the normalization condition in Eq.~\eqref{eq:normalization} with respect to time gives

\begin{equation}
\int \frac{\partial p_t(x)}{\partial t}\,dx=0.
\end{equation}

Substituting Eq.~\eqref{eq:density_score}, we obtain

\begin{equation}
\label{eq:score_conservation}
\boxed{
\int p_t(x)s_t(x)\,dx=0.
}
\end{equation}

Equation~\eqref{eq:score_conservation} establishes that the probability-weighted temporal score has zero mean at every instant. Consequently, the total probability mass associated with increasing-density regions must equal the total probability mass associated with decreasing-density regions.

This conservation identity provides the mathematical foundation for constructing an effective jump-process representation of the probability evolution. In the following section, we use this property to decompose the temporal score into positive and negative components and formulate a probability-conserving transition mechanism between source and destination regions.

\section{Effective Jump-Process Construction}

\subsection{Positive and Negative Components of the Temporal Score}

The temporal score describes the local relative rate of change of the probability density:
\begin{equation}
s_t(x)=\partial_t\log p_t(x).
\end{equation}

To construct an effective jump process, we decompose the temporal score into its positive and negative components:
\begin{align}
s_t^+(x)&=\max\{s_t(x),0\},\\
s_t^-(x)&=\max\{-s_t(x),0\}.
\end{align}
These components satisfy
\begin{equation}
s_t(x)=s_t^+(x)-s_t^-(x),
\end{equation}
with both $s_t^+(x)$ and $s_t^-(x)$ non-negative.

The positive component identifies regions in which the probability density increases, whereas the negative component identifies regions in which it decreases. We quantify the corresponding probability activities by
\begin{align}
A^+(t)&=\int p_t(x)s_t^+(x)\,dx,\\
A^-(t)&=\int p_t(x)s_t^-(x)\,dx.
\end{align}

Since the probability density is normalized at every time,
\begin{equation}
\int p_t(x)\,dx=1,
\end{equation}
its time derivative satisfies
\begin{equation}
\int \partial_t p_t(x)\,dx=0.
\end{equation}
Using $\partial_t p_t(x)=p_t(x)s_t(x)$, we obtain
\begin{equation}
\int p_t(x)\left[s_t^+(x)-s_t^-(x)\right]dx=0.
\end{equation}
Consequently,
\begin{equation}
\boxed{A^+(t)=A^-(t)=A(t).}
\end{equation}

The equality of these two activities expresses probability conservation: the total probability mass removed from regions of decreasing density must equal the total probability mass added to regions of increasing density. We refer to $A(t)$ as the instantaneous redistribution activity (also called the jump activity below).

\subsection{Source and Destination Distributions}

For times at which $A(t)>0$, we define two normalized probability distributions:
\begin{align}
\rho_t^-(x)&=
\frac{p_t(x)s_t^-(x)}{A(t)},\\
\rho_t^+(x)&=
\frac{p_t(x)s_t^+(x)}{A(t)}.
\end{align}

By construction,
\begin{equation}
\int \rho_t^-(x)\,dx
=
\int \rho_t^+(x)\,dx=1.
\end{equation}

The distribution $\rho_t^-$ identifies the source regions from which probability mass is removed, while $\rho_t^+$ identifies the destination regions into which probability mass is added. Thus, the temporal score provides a natural decomposition of the instantaneous density evolution into probability loss and probability gain.

We now construct an effective jump mechanism using these two distributions. At a given time $t$, a particle at state $x$ leaves its current state with instantaneous rate
\begin{equation}
\boxed{\lambda_t(x)=s_t^-(x).}
\end{equation}
Conditional on a jump occurring, its destination $y$ is sampled from the normalized destination distribution $\rho_t^+(y)$.

Accordingly, the destination probability measure is
\begin{equation}
Q_t(x,dy)=\rho_t^+(y)\,dy,
\end{equation}
which is independent of the source state $x$ in this particular construction. Combining the jump rate and destination distribution gives the rate kernel
\begin{equation}
\boxed{
K_t(x,dy)=s_t^-(x)\rho_t^+(y)\,dy.
}
\end{equation}

Here, $K_t(x,dy)$ is an instantaneous transition-rate measure rather than a normalized transition probability. Its total rate is
\begin{equation}
\int K_t(x,dy)=s_t^-(x).
\end{equation}

This construction defines one possible effective jump mechanism consistent with the prescribed probability-density evolution. Physically, it is the same picture as population transfer in a kinetic master equation~\cite{vanKampen}: regions whose density is falling ($s_t<0$) act as sources and lose population at a rate $s_t^-$, and this population is deposited in the regions whose density is rising ($s_t>0$), in proportion to how fast they are filling.

\subsection{Infinitesimal Generator}

The infinitesimal generator of the resulting time-inhomogeneous jump process acts on a sufficiently regular test function $f$ as
\begin{equation}
\mathcal{L}_t f(x)
=
\int [f(y)-f(x)]K_t(x,dy).
\end{equation}

Substituting the rate kernel yields
\begin{align}
\mathcal{L}_t f(x)
&=
s_t^-(x)
\int [f(y)-f(x)]\rho_t^+(y)\,dy\\
&=
s_t^-(x)
\left[
\int f(y)\rho_t^+(y)\,dy-f(x)
\right].
\end{align}

Therefore, the effective jump generator is
\begin{equation}
\boxed{
\mathcal{L}_t f(x)
=
s_t^-(x)
\left[
\int f(y)\rho_t^+(y)\,dy-f(x)
\right].
}
\label{eq:effective_jump_generator}
\end{equation}

The two terms have distinct interpretations. The first describes the expected contribution of the destination states, while the second accounts for the removal of probability mass from the current state.

For a process with marginal density $p_t$, the generator determines the evolution of the expectation of any suitable observable:
\begin{equation}
\frac{d}{dt}\mathbb{E}_{p_t}[f(X_t)]
=
\mathbb{E}_{p_t}[\mathcal{L}_t f(X_t)].
\end{equation}
Equivalently,
\begin{equation}
\frac{d}{dt}\int f(x)p_t(x)\,dx
=
\int p_t(x)\mathcal{L}_t f(x)\,dx.
\label{eq:generator_expectation}
\end{equation}

\subsection{Derivation of the Master Equation}

We now show that the constructed generator reproduces the prescribed probability-density evolution.

Substituting Eq.~\eqref{eq:effective_jump_generator} into Eq.~\eqref{eq:generator_expectation}, we obtain
\begin{align}
\frac{d}{dt}\int f(x)p_t(x)\,dx
&=
\int p_t(x)s_t^-(x)
\left[
\int f(y)\rho_t^+(y)\,dy-f(x)
\right]dx\\
&=
\left[\int p_t(x)s_t^-(x)\,dx\right]
\left[\int f(y)\rho_t^+(y)\,dy\right]
\nonumber\\
&\qquad
-\int f(x)p_t(x)s_t^-(x)\,dx.
\end{align}

Using the definition of the activity,
\begin{equation}
\int p_t(x)s_t^-(x)\,dx=A(t),
\end{equation}
and the destination distribution,
\begin{equation}
A(t)\rho_t^+(x)=p_t(x)s_t^+(x),
\end{equation}
the expectation evolution becomes
\begin{align}
\frac{d}{dt}\int f(x)p_t(x)\,dx
&=
A(t)\int f(x)\rho_t^+(x)\,dx
-\int f(x)p_t(x)s_t^-(x)\,dx\\
&=
\int f(x)p_t(x)
\left[s_t^+(x)-s_t^-(x)\right]dx.
\end{align}

Since this identity holds for arbitrary suitable test functions $f$, the corresponding forward master equation is
\begin{equation}
\frac{\partial p_t(x)}{\partial t}
=
p_t(x)s_t^+(x)-p_t(x)s_t^-(x).
\end{equation}

Recalling that $s_t=s_t^+-s_t^-$, we finally obtain
\begin{equation}
\boxed{
\partial_t p_t(x)=p_t(x)s_t(x).
}
\label{eq:jump_master_equation}
\end{equation}

This is precisely the density evolution specified by the original probability path. Hence, the constructed jump generator reproduces the prescribed marginal probability evolution exactly at the continuous mathematical level.

Importantly, this equivalence concerns the evolution of the marginal density. It does not imply that the original continuous trajectories physically consist of discontinuous jumps. Rather, the jump process provides an alternative stochastic representation of the same one-time probability-density evolution. Moreover, the construction is not unique: different transition kernels can, in principle, generate the same prescribed marginal evolution.

When $A(t)=0$, both positive and negative activities vanish. In this case, $p_t(x)s_t(x)=0$ almost everywhere, and the density is instantaneously stationary. The normalized source and destination distributions are then unnecessary and need not be defined.

\subsection{KL Divergence Evolution from the Jump Generator}

Having established the effective jump-process representation, we now examine how probability redistribution governs convergence towards the target data distribution. We quantify this convergence using the Kullback--Leibler (KL) divergence between the evolving density $p_t(x)$ and the target density $p_{\mathrm{data}}(x)$:
\begin{equation}
D(t)
=
D_{\mathrm{KL}}(p_t\|p_{\mathrm{data}})
=
\int p_t(x)
\log\frac{p_t(x)}{p_{\mathrm{data}}(x)}
\,dx.
\label{eq:kl_definition}
\end{equation}

We introduce the log-density discrepancy
\begin{equation}
g_t(x)
=
\log\frac{p_t(x)}{p_{\mathrm{data}}(x)}.
\label{eq:log_density_discrepancy}
\end{equation}
This quantity measures the local difference between the evolving density and the target density on a logarithmic scale.

Differentiating Eq.~\eqref{eq:kl_definition} with respect to time gives
\begin{align}
\frac{dD(t)}{dt}
&=
\int \partial_t p_t(x)
\log\frac{p_t(x)}{p_{\mathrm{data}}(x)}\,dx
+
\int p_t(x)
\partial_t\log p_t(x)\,dx\\
&=
\int \partial_t p_t(x)g_t(x)\,dx
+
\int \partial_t p_t(x)\,dx.
\end{align}

The second term vanishes because the probability density remains normalized:
\begin{equation}
\int \partial_t p_t(x)\,dx=0.
\end{equation}
Therefore,
\begin{equation}
\frac{dD(t)}{dt}
=
\int \partial_t p_t(x)g_t(x)\,dx.
\label{eq:kl_derivative}
\end{equation}

Using the master equation derived in the previous section,
\begin{equation}
\partial_t p_t(x)
=
p_t(x)\left[s_t^+(x)-s_t^-(x)\right],
\end{equation}
we obtain
\begin{align}
\frac{dD(t)}{dt}
&=
\int p_t(x)s_t^+(x)g_t(x)\,dx
\nonumber\\
&\quad-
\int p_t(x)s_t^-(x)g_t(x)\,dx.
\label{eq:kl_source_destination}
\end{align}

The first integral represents the contribution from regions where probability density increases, while the second represents the contribution from regions where probability density decreases.

\begin{figure}[htbp]
    \centering
    \hspace*{-1cm}
    \includegraphics[width=1.1\linewidth]{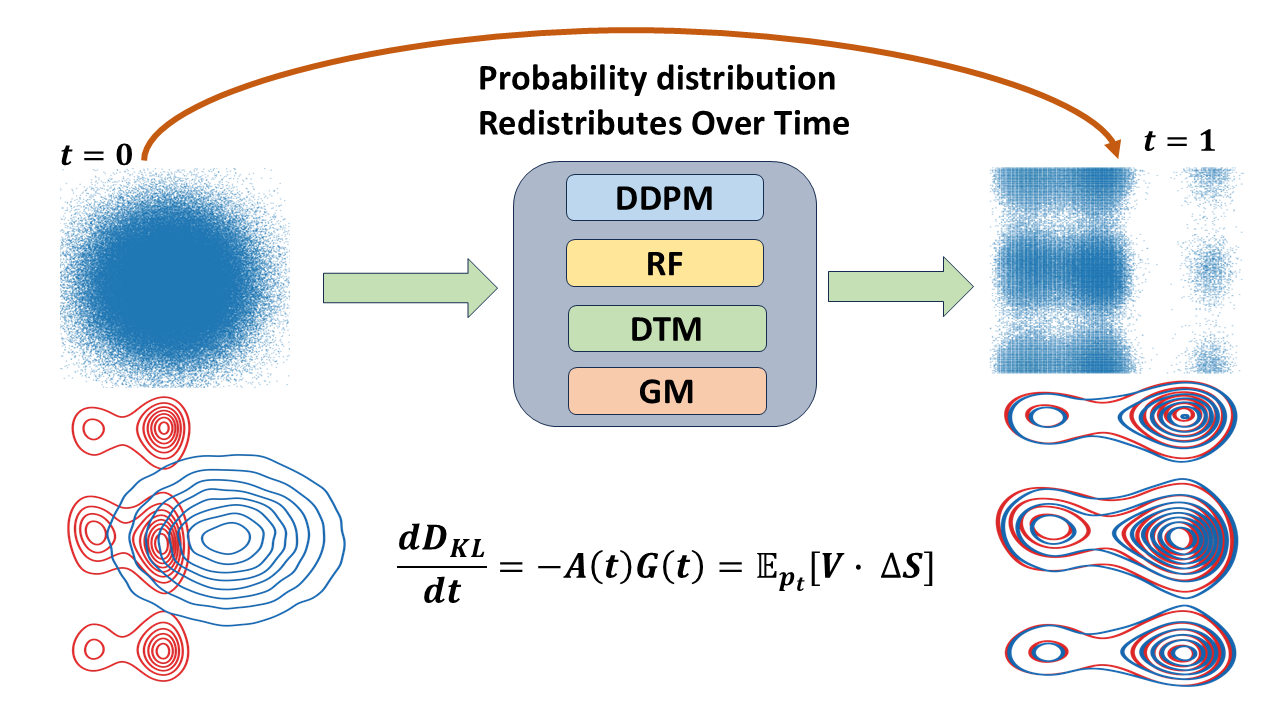}
\caption{\textbf{Probability redistribution in generative models.} Schematic representation of the evolution of probability distributions from an initial Gaussian distribution to the data distribution using four generative approaches: denoising diffusion probabilistic model (DDPM), rectified flow (RF), difference transition matching model (DTM), and generator matching model (GM). The upper panel illustrates the redistribution of probability mass over time, while the lower panel depicts the corresponding evolution of the probability distribution. The temporal evolution of the Kullback--Leibler (KL) divergence is characterized by
$\frac{dD_{\mathrm{KL}}}{dt}=-A(t)G(t)=\mathbb{E}_{p_t}\left[\mathbf{V}\cdot\Delta\mathbf{S}\right]$,
where $A(t)$ and $G(t)$ represent the redistribution activity and effectiveness, respectively, $\mathbf{V}$ denotes the generative velocity, and $\Delta\mathbf{S}$ represents the difference in score functions between the evolving and reference distributions. This formulation connects the redistribution of probability mass to the temporal change in distributional discrepancy.}
\label{fig:probability_redistribution}
\end{figure}

\subsection{Source and Destination Discrepancies}

To characterize the average discrepancy associated with probability redistribution, we define the mean log-density discrepancy over destination regions as
\begin{equation}
G_d(t)
=
\frac{1}{A(t)}
\int p_t(x)s_t^+(x)g_t(x)\,dx,
\label{eq:destination_discrepancy}
\end{equation}
and the corresponding mean discrepancy over source regions as
\begin{equation}
G_s(t)
=
\frac{1}{A(t)}
\int p_t(x)s_t^-(x)g_t(x)\,dx.
\label{eq:source_discrepancy}
\end{equation}

These quantities can also be expressed as expectations with respect to the normalized destination and source distributions:
\begin{align}
G_d(t)
&=
\int \rho_t^+(x)g_t(x)\,dx,\\
G_s(t)
&=
\int \rho_t^-(x)g_t(x)\,dx.
\end{align}

Thus, $G_d(t)$ measures the average log-density discrepancy at locations receiving probability mass, whereas $G_s(t)$ measures the corresponding discrepancy at locations losing probability mass.

Substituting these definitions into Eq.~\eqref{eq:kl_source_destination} gives
\begin{equation}
\frac{dD(t)}{dt}
=
A(t)G_d(t)-A(t)G_s(t).
\end{equation}

We now define the redistribution effectiveness as the difference between the mean source and destination discrepancies:
\begin{equation}
{
G(t)=G_s(t)-G_d(t).
}
\label{eq:redistribution_effectiveness}
\end{equation}

Combining the preceding expressions yields the central result:
\begin{equation}
{
\frac{dD_{\mathrm{KL}}(p_t\|p_{\mathrm{data}})}{dt}
= -
A(t)G(t).
}
\label{eq:activity_effectiveness_decomposition}
\end{equation}

This relation decomposes the instantaneous KL convergence into two distinct contributions:

\begin{itemize}
    \item \textbf{Redistribution activity, $A(t)$:} quantifies the instantaneous rate at which probability mass is removed from source regions and added to destination regions.

    \item \textbf{Redistribution effectiveness, $G(t)$:} quantifies the difference between the average log-density discrepancy at source and destination locations.
\end{itemize}

The product $A(t)G(t)$ therefore determines the instantaneous rate of change of the KL divergence.

\subsection{Interpretation of the Activity--Effectiveness Decomposition}

The decomposition in Eq.~\eqref{eq:activity_effectiveness_decomposition} provides a direct interpretation of the convergence dynamics.

When $A(t)>0$ and $G(t)>0$, probability mass is removed, on average, from regions with larger log-density discrepancy and redistributed towards regions with smaller discrepancy. Consequently,
\begin{equation}
\frac{dD(t)}{dt}<0,
\end{equation}
and the KL divergence decreases.

Conversely, when $A(t)>0$ and $G(t)<0$, the average discrepancy at destination locations exceeds that at source locations. The redistribution then increases the KL divergence:
\begin{equation}
\frac{dD(t)}{dt}>0.
\end{equation}

If $G(t)=0$, the source and destination regions have equal mean log-density discrepancy, and the instantaneous KL derivative vanishes even when probability redistribution is active.

These observations distinguish the magnitude of probability redistribution from its effectiveness in reducing the discrepancy with the target distribution. In particular, a large activity does not necessarily imply rapid convergence. The redistribution must also preferentially transfer probability mass from regions of larger discrepancy to regions of smaller discrepancy.

When $A(t)=0$, the positive and negative activities both vanish. The density is then instantaneously stationary, and
\begin{equation}
\frac{dD(t)}{dt}=0.
\end{equation}
The normalized source and destination distributions, and hence $G_s(t)$ and $G_d(t)$, need not be defined at such times.

Importantly, the decomposition does not impose monotonic decrease of the KL divergence along an arbitrary probability path. The sign of $G(t)$ determines whether the instantaneous redistribution reduces or increases the divergence. Thus, the framework also describes intervals in which a generative process temporarily moves away from the target distribution before subsequently converging.

\section{System and Models}

To investigate the generality of the proposed effective redistribution framework, we consider four generative models that employ different mechanisms for evolving probability distributions during sampling: stochastic diffusion, deterministic transport, Markovian transitions, and generator-based dynamics.

\subsection{Generative Models}

We consider the following four generative models:

\begin{enumerate}
    \item \textbf{Denoising Diffusion Probabilistic Model (DDPM):}
    A stochastic generative model in which configurations evolve through a sequence of probabilistic denoising steps.

    \item \textbf{Rectified Flow (RF):}
    A deterministic transport model that generates configurations by evolving samples along learned continuous-time velocity fields.

    \item \textbf{Difference Transition Matching (DTM):}
    A generative model based on Markov transition dynamics, where probability mass is redistributed through successive discrete-state transitions.

    \item \textbf{Generator Matching (GM):}
    A generative model that characterizes the evolution of probability distributions through a learned generator kernel, governing the transition rates between configurations.
\end{enumerate}

These models provide distinct realizations of generative sampling dynamics, enabling us to examine whether their evolution can be consistently described through an effective jump-based redistribution framework. We provide the mathematical details of DTM and GM in Sections~I and II of the Supplementary Material, respectively.

\subsection{Molecular System}

As a test system, we consider the Trp-cage mini-protein. The molecular configurations are represented using 19 backbone dihedral angle pairs \((\psi,\phi)\), resulting in a 38-dimensional configuration vector:

\begin{equation}
\mathbf{X}_{\mathrm{Trp}} =
[\psi_1,\phi_1,\ldots,\psi_{19},\phi_{19}]
\in \mathbb{R}^{38}.
\end{equation}

The reference molecular dynamics trajectory consists of 100 \(\mu\mathrm{s}\) of simulation data generated using the a99SB-disp force field by D. E. Shaw Research on the Anton supercomputer~\cite{Robustelli}. 

To investigate the behavior of generative models under limited-data conditions, we train the models using a randomly selected subset corresponding to 10\% of the available reference configurations. The remaining reference data provide the basis for evaluating the generated distributions and their convergence toward the reference molecular conformational distribution.

\subsection{Training Protocol}

All four generative models employ Transformer-based~\cite{Transformer} learning networks to parameterize their respective sampling dynamics. For DDPM, RF, and DTM, we use the same time-conditioning defined as

\begin{equation}
f_\theta:\mathbb{R}^{d}\times[0,1]\rightarrow\mathbb{R}^{d},
\end{equation}

where \(d=38\) denotes the dimensionality of the Trp-cage configuration space. Using a common architecture and training configuration for these three models allows us to investigate differences arising primarily from their underlying generative mechanisms.

The DDPM, RF, and DTM models share the following training hyperparameters: hidden dimension of 256, six Transformer layers, eight attention heads, and dropout probability of 0.2. All three models are trained for 50,000 epochs using a batch size of 4096 and the AdamW optimizer with a learning rate of \(5\times10^{-5}\) and weight decay of \(10^{-4}\)~\cite{Adam,AdamW}.

For DDPM, the diffusion process consists of \(T=1000\) timesteps. RF uses its continuous-time formulation for learning the transport dynamics. DTM employs 200 discrete transitions (\(\mathrm{TM\_STEPS}=200\)), with 200 ODE integration steps for each inner transition.

The GM model employs a separate Transformer configuration to parameterize the generator kernel. Its network consists of four Transformer layers, four attention heads, a model dimension of 256, and a dropout probability of 0.1. The model is trained for 50,000 epochs with a batch size of 4096 using the AdamW optimizer, with a learning rate of \(10^{-4}\) and weight decay of \(10^{-5}\). The generator kernel is constructed using 512 discretization bins with a bin limit of 8.0, and the maximum training time is set to \(T_{\max}=0.97\).

All models are built using PyTorch~\cite{pytorch}.

\subsection{Estimation of Redistribution Quantities}

For each generative model, we obtain trajectories of the form

\begin{equation}
\mathbf{X}\in\mathbb{R}^{T\times N\times d},
\end{equation}

where \(T\) denotes the number of sampling time steps, \(N\) is the number of generated samples, and \(d\) is the dimensionality of the data. We generate \(N=250{,}000\) samples for each model. The number of sampling steps is \(T=200\) for rectified flow (RF), difference transition matching (DTM), and generator matching (GM), whereas \(T=1000\) for the denoising diffusion probabilistic model (DDPM). These sampling steps correspond to 200 Euler integration iterations for RF and DTM, 200 jumps for GM, and 1000 denoising steps for DDPM. For a consistent comparison across models, we normalize the sampling time to the interval \(t\in[0,1]\).

To analyze the evolution of the generated probability distributions, we construct a common two-dimensional spatial grid for each conformational coordinate pair using histogram-based density estimation. The probability density is evaluated at every sampling time on this grid. We then calculate the KL divergence between the generated and reference distributions through numerical integration over the grid. The temporal score is estimated using finite differences of the logarithm of the time-dependent probability density. We decompose this score into its positive and negative components, representing regions of increasing and decreasing probability density, respectively. Using these components together with the estimated probability density, we calculate the source and destination activities through numerical integration over the spatial grid. The corresponding source and destination discrepancies are subsequently obtained by evaluating their respective weighted integrals over the same grid.

For the velocity--score interaction analysis, we estimate the velocity of the generated trajectories using finite differences along the sampling-time dimension. The spatial score is obtained from the spatial gradient of the logarithm of the estimated probability density at each sampling time. We evaluate the velocity--score interaction by computing the empirical expectation of their inner product over the generated samples at each time point. Additionally, we calculate the individual contributions from the \(\psi\) and \(\phi\) coordinates separately to examine their respective roles in the distributional evolution.

The complete computational procedures, including density estimation, KL divergence calculation, temporal-score decomposition, activity and discrepancy estimation, and velocity--score analysis, are provided in Sections III, IV, and V of the Supplementary Information.

\section{Results}

The results are organized as follows. We first show how the marginal KL divergence evolves for each model (Sec.~V.A), then check that the jump representation reproduces the KL derivative and conserves probability (Sec.~V.B), and then split the KL derivative into activity and effectiveness (Sec.~V.C). Finally, we compare with the velocity--score description (Sec.~V.D) and resolve it into $\psi$ and $\phi$ contributions (Sec.~V.E).

\subsection{Evolution of Marginal KL Divergence}

\begin{figure}[htbp]
    \centering
    \hspace*{-1cm}
    \includegraphics[width=1.1\linewidth]{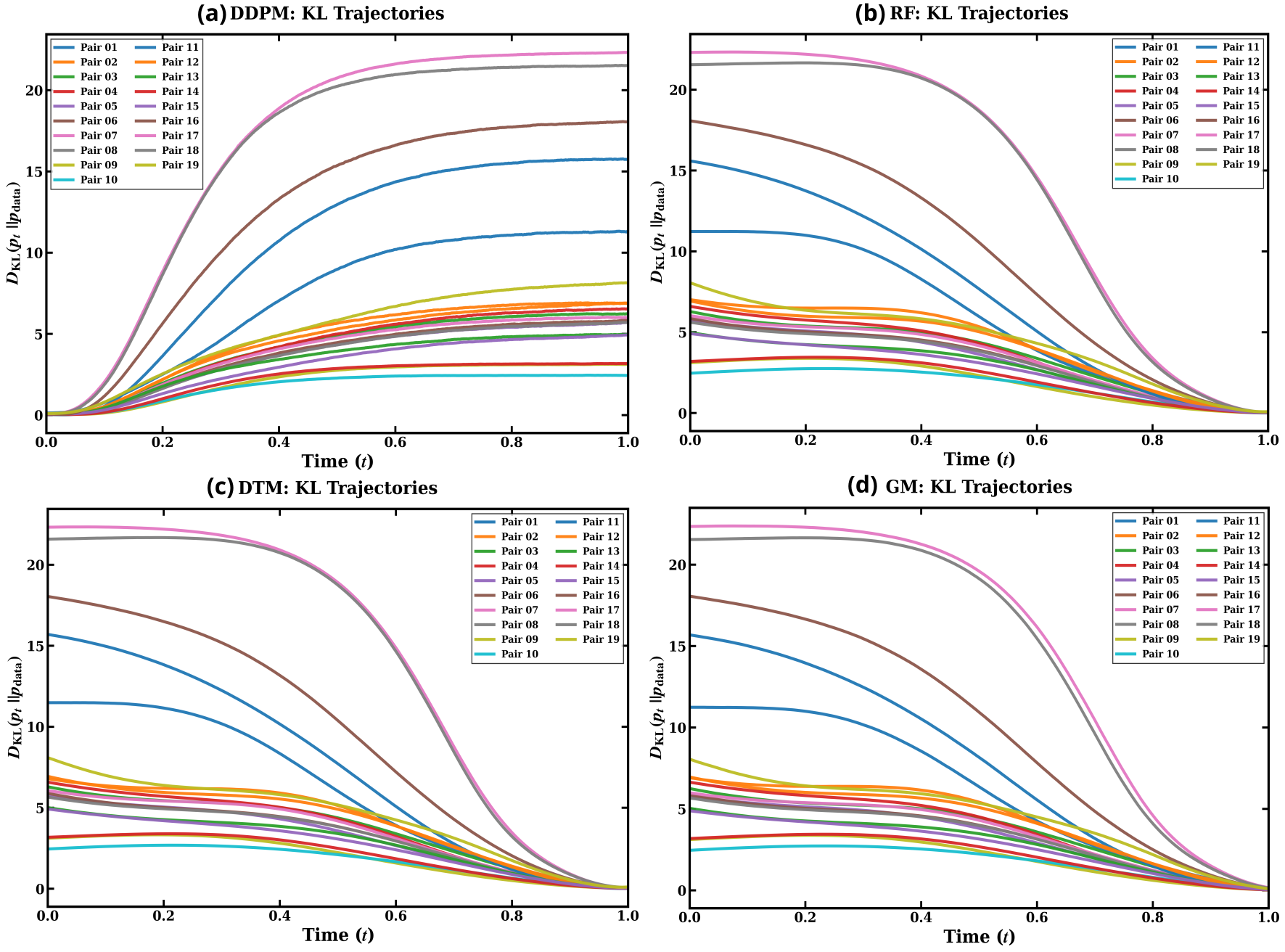}
\caption{\textbf{Evolution of marginal KL divergence across the 19 $(\psi,\phi)$ backbone dihedral pairs of Trp-cage.}
The temporal evolution of the marginal KL divergence between the generated distributions and the corresponding reference distributions is shown for all 19 backbone dihedral pairs. Panels (a)--(d) correspond to DDPM, rectified flow (RF), difference transition matching (DTM), and generator matching (GM), respectively. }
    \label{fig:KL}
\end{figure}

 Figure~\ref{fig:KL} shows the marginal KL divergence for each of the 19 $(\psi,\phi)$ pairs as a function of generation time, from noise ($t=0$) to the generated ensemble ($t=1$); DDPM is read in reverse-diffusion order so that all four models share this convention.

 For RF, DTM and GM, the KL divergence changes little at first and then falls steeply at intermediate-to-late times, approaching zero at the end of sampling. DDPM instead stays far from the target for most of the reverse process and collapses abruptly late in sampling. In all four models, the rate of convergence varies strongly with time and between dihedral pairs. The KL curves show \emph{when} convergence happens but not \emph{why}; the jump representation addresses this question.

\subsection{Consistency Checks: KL Divergence Evolution and Probability Conservation}

\begin{figure}
   \centering
    \hspace*{-1cm}
   \includegraphics[width=1.2\linewidth]{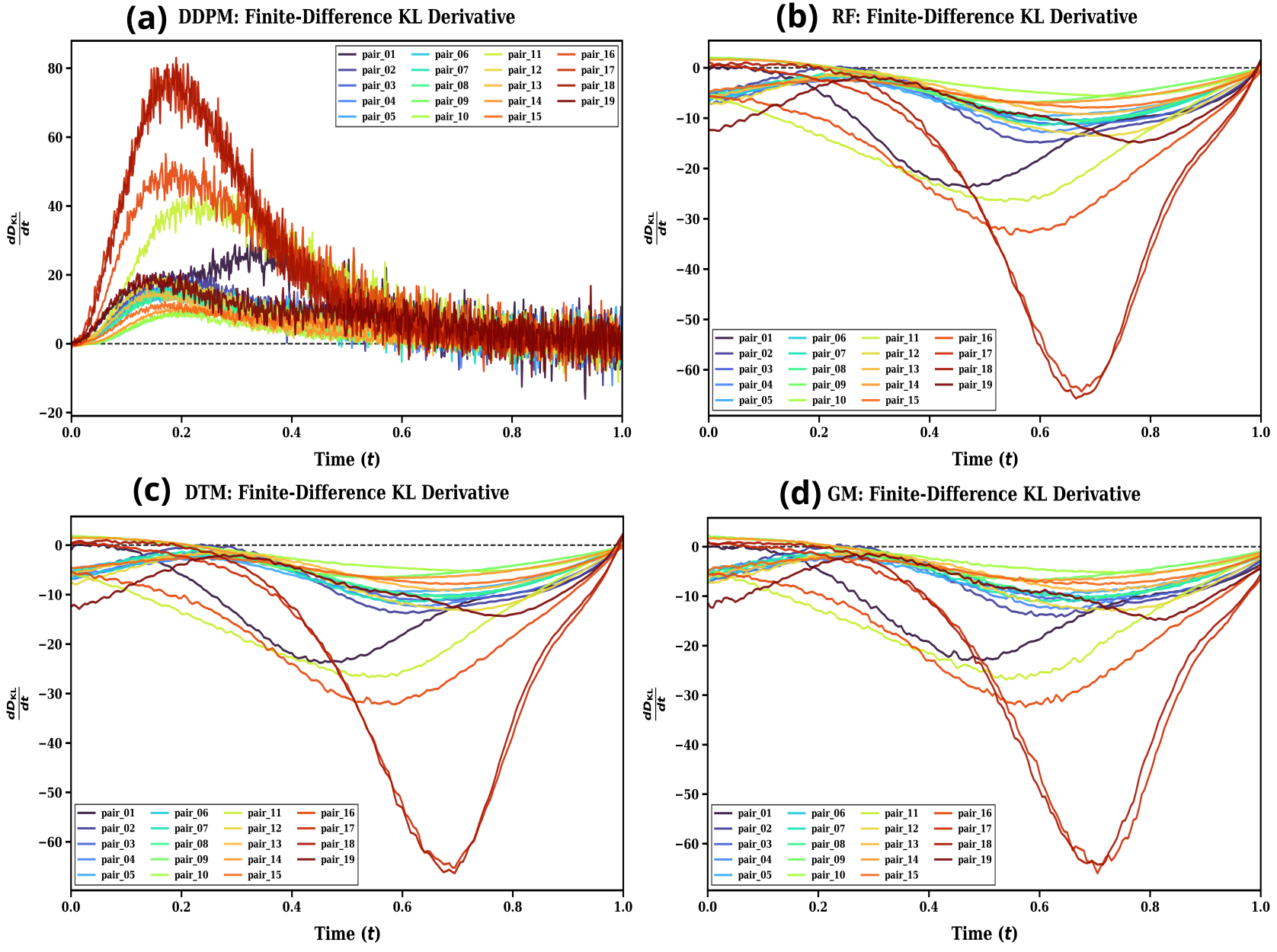}
\caption{\textbf{Finite-difference estimates of the KL divergence derivative across the 19 $(\psi,\phi)$ backbone dihedral pairs of Trp-cage.}
The time derivative of the marginal KL divergence is estimated using finite differences along the normalized sampling trajectory. Panels (a)--(d) show the results for DDPM, RF, DTM, and GM, respectively. Positive values indicate an increase in divergence from the reference distribution, whereas negative values indicate a decrease. }
        \label{fig:fd}
\end{figure}

\begin{figure}[htbp]
    \centering
    \hspace*{-1cm}
    \includegraphics[width=1.1\linewidth]{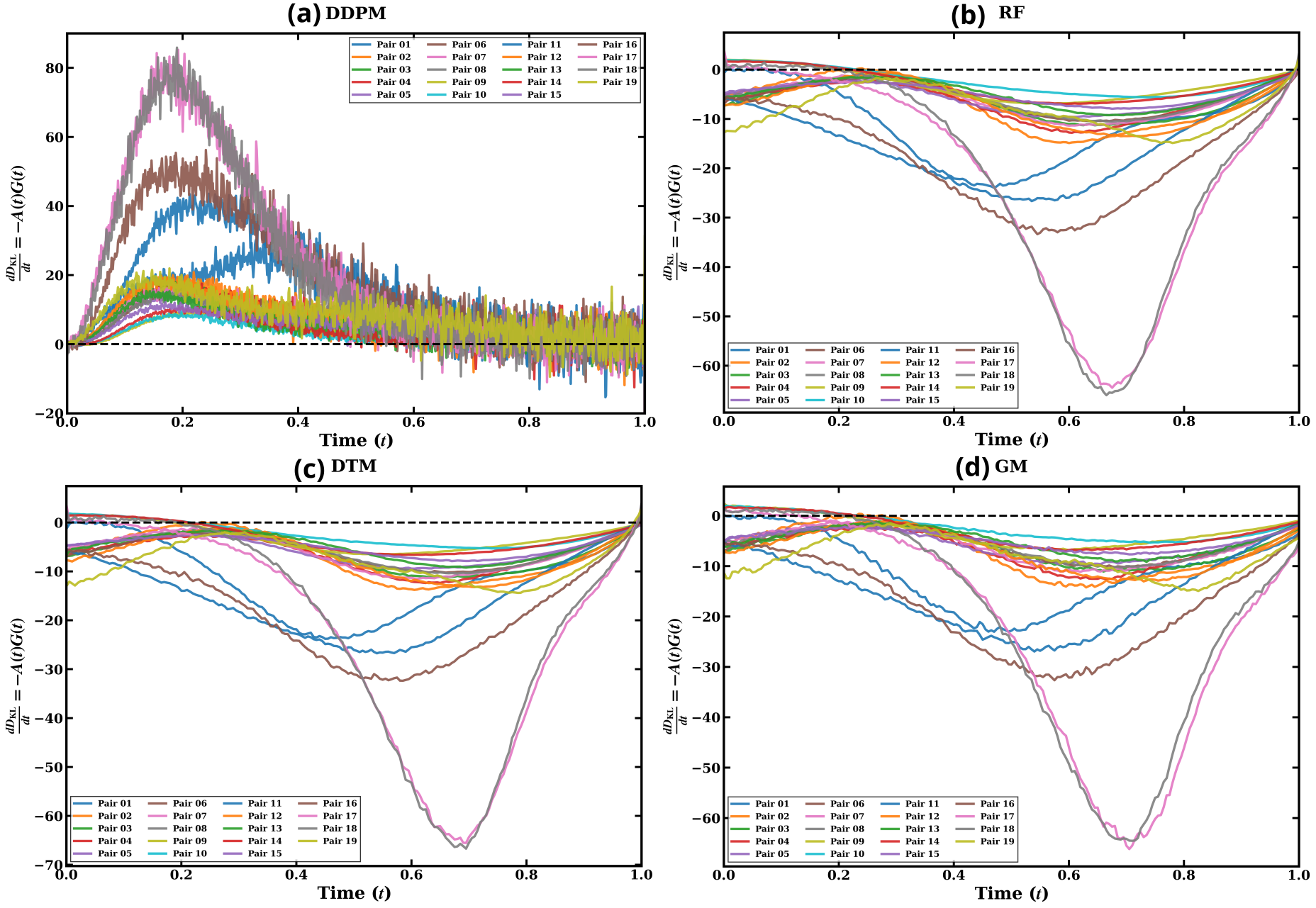}
\caption{\textbf{Theoretical KL divergence derivative obtained from the effective redistribution formulation.}
The temporal evolution of the theoretical KL divergence derivative, $dD_{\mathrm{KL}}(t)/dt$, is evaluated for all 19 $(\psi,\phi)$ backbone dihedral pairs of Trp-cage. Panels (a)--(d) correspond to DDPM, RF, DTM, and GM, respectively. Compare with the finite-difference estimates in Fig.~\ref{fig:fd}. }
    \label{fig:redistribution}
\end{figure}

 We first check that the jump representation is evaluated consistently. Figure~\ref{fig:fd} shows the KL derivative estimated by finite differences, and Fig.~\ref{fig:redistribution} the same derivative computed from the jump representation, $-A(t)G(t)$. For DDPM, derivatives computed in the forward-diffusion ordering are converted to generation time, $u=1-t$, through

\begin{equation}
\frac{d\widetilde{D}_{\mathrm{KL}}^{\mathrm{DDPM}}}{du}
=
-\left.
\frac{dD_{\mathrm{KL}}^{\mathrm{DDPM}}}{dt}
\right|_{t=1-u}.
\label{eq:DDPM_derivative}
\end{equation}
so that a positive derivative in the forward ordering becomes a negative one during generation (Supplementary Section~VI). In generation time, the DDPM derivative stays close to zero for most of the trajectory and becomes strongly negative late in sampling, which is the collapse seen in Fig.~\ref{fig:KL}. RF, DTM and GM show predominantly negative derivatives, strongest at $t\approx0.6$--$0.75$. The finite-difference and jump-based derivatives agree closely for all four models. Because both are computed from the same estimated densities, this agreement is a check of numerical consistency rather than an independent prediction. It also shows that the decomposition does not impose monotonic convergence: it follows the instantaneous sign of the change in KL divergence.

\begin{figure}[htbp]
    \centering
    \hspace*{-1cm}
    \includegraphics[width=1.1\linewidth]{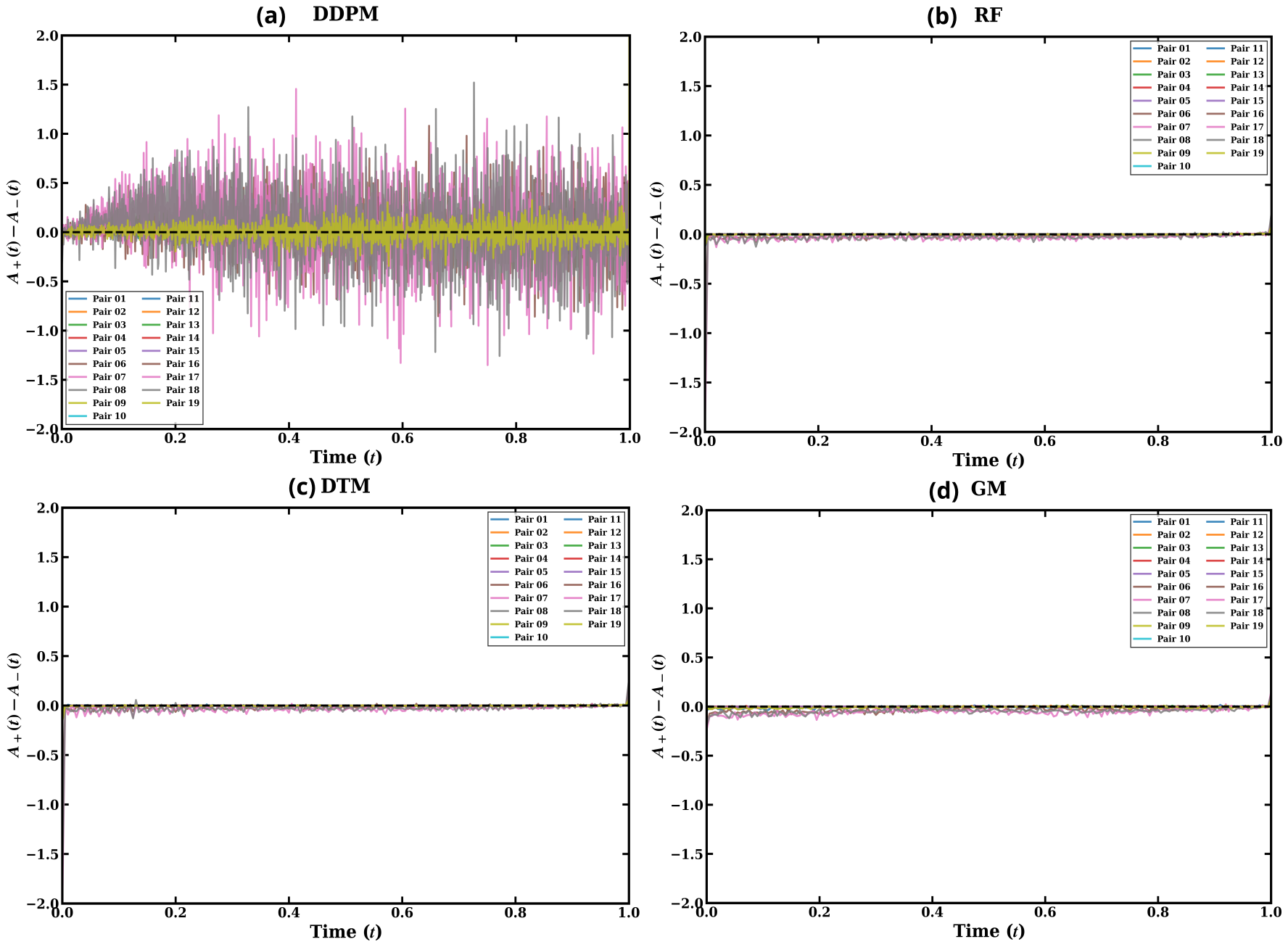}
\caption{\textbf{Source--destination activity balance across the 19 $(\psi,\phi)$ backbone dihedral pairs of Trp-cage.}
The activity imbalance, $\Delta A(t)=A^{+}(t)-A^{-}(t)$, is shown as a function of normalized sampling time for all 19 dihedral pairs. Panels (a)--(d) correspond to DDPM, RF, DTM, and GM, respectively. The fluctuations around zero indicate an approximate balance between the activity associated with probability entering and leaving configurations. }
    \label{fig:activity}
\end{figure}

  A second check is probability conservation, which requires the activities of gain and loss to balance, $A^+(t)=A^-(t)$. The imbalance $\Delta A(t)=A^+(t)-A^-(t)$ (Fig.~\ref{fig:activity}) stays close to zero for all four models. It fluctuates more for DDPM, whose stochastic sampling steps make the density estimates noisier. Since the balance follows from normalization, it confirms that the numerical estimates neither create nor destroy probability, which is a prerequisite for interpreting $A(t)$ and $G(t)$ below.

\subsection{Activity and Redistribution Effectiveness}

\begin{figure}
   \centering
    \hspace*{-1cm}
   \includegraphics[width=1.2\linewidth]{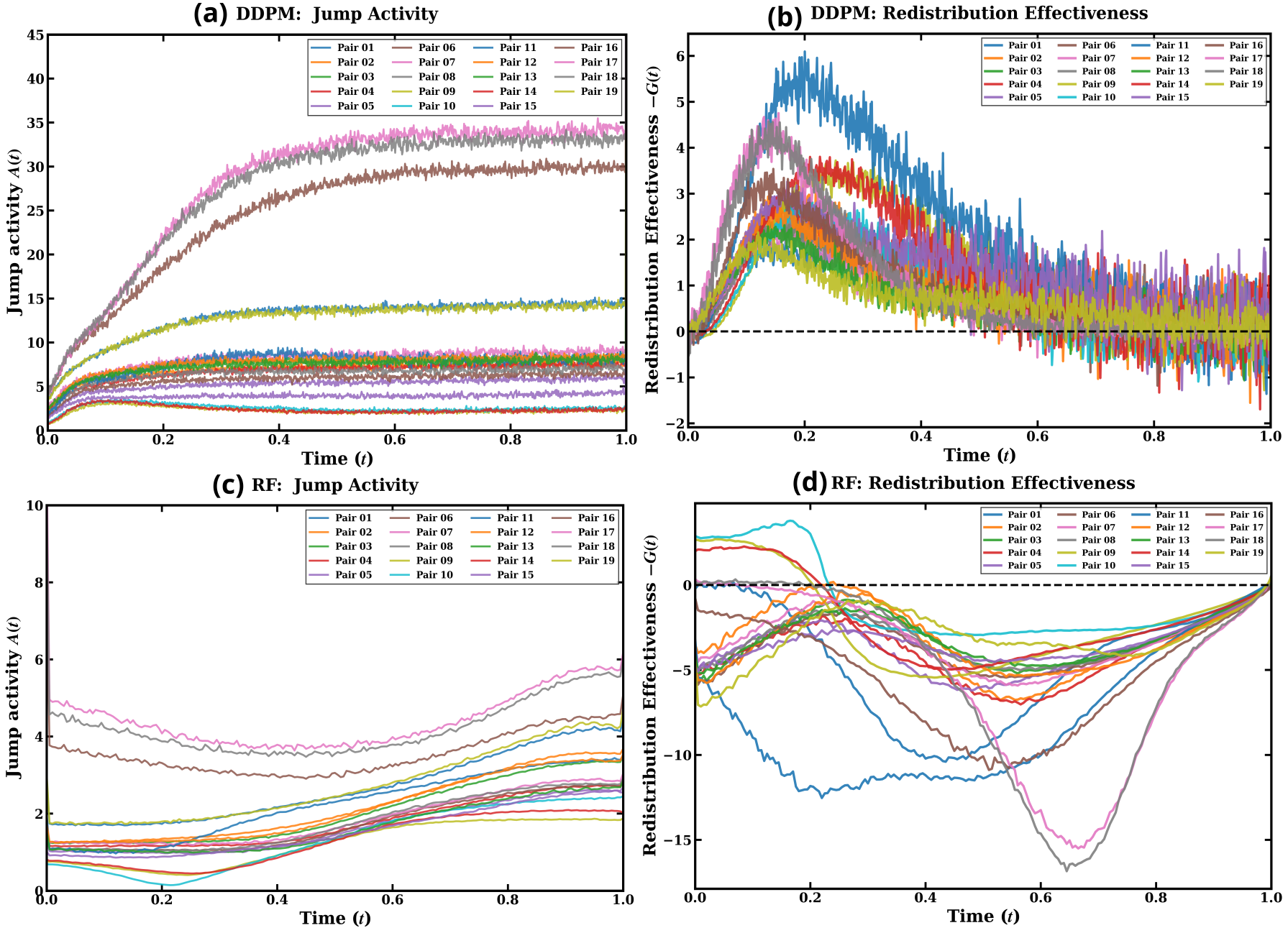}
\caption{\textbf{Jump activity and redistribution effectiveness in DDPM and rectified flow.}
The temporal evolution of the effective jump activity, $A(t)$, and the negative redistribution effectiveness, $-G(t)$, is shown for all 19 $(\psi,\phi)$ backbone dihedral pairs. Panels (a) and (b) show $A(t)$ and $-G(t)$ for DDPM, respectively, while panels (c) and (d) show the corresponding quantities for RF.  Their product determines the theoretical KL divergence derivative through $dD_{\mathrm{KL}}(t)/dt=A(t)[-G(t)]$.}
        \label{fig:diff_rf}
\end{figure}

\begin{figure}
   \centering
    \hspace*{-1cm}
   \includegraphics[width=1.2\linewidth]{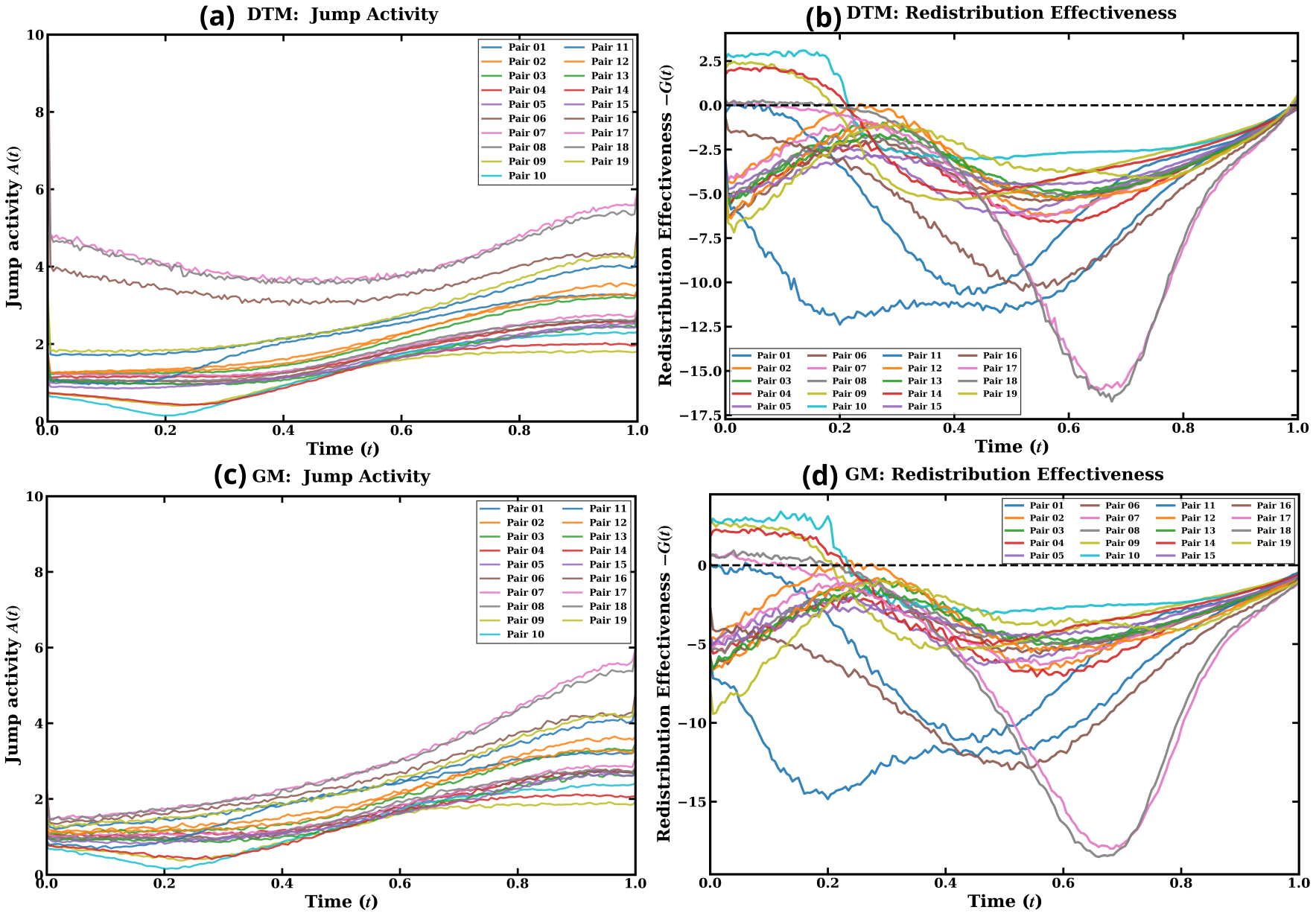}
\caption{\textbf{Jump activity and redistribution effectiveness in DTM and GM.}
The temporal evolution of the effective jump activity, $A(t)$, and the negative redistribution effectiveness, $-G(t)$, is shown for all 19 $(\psi,\phi)$ backbone dihedral pairs. Panels (a) and (b) show $A(t)$ and $-G(t)$ for DTM, respectively, while panels (c) and (d) show the corresponding quantities for GM. }
        \label{fig:dtm_gm}
\end{figure}

  We now separate the two factors in Eq.~\eqref{eq:activity_effectiveness_decomposition}. Because $A(t)\ge0$, the sign of the KL derivative is set by $-G(t)$ alone; we therefore plot $-G(t)$, so that its negative excursions mark the intervals of effective convergence (Figs.~\ref{fig:diff_rf} and \ref{fig:dtm_gm}; DDPM in generation time).

 The two factors behave differently in time. In RF, the activity stays small and varies slowly, yet $-G(t)$ becomes strongly negative at $t\approx0.6$--$0.75$, which is where the KL divergence falls fastest. DTM follows the same pattern, with the strongest contributions concentrated in a few dihedral pairs. In GM, the activity rises steadily through sampling while $-G(t)$ develops strong negative excursions at intermediate-to-late times. In DDPM, both factors vary along the reverse trajectory, and their product produces the late collapse. In every case, the intervals of rapid convergence are marked by the effectiveness, not by the activity: a large transfer of probability between regions that are equally misrepresented leaves the KL divergence unchanged, whereas a modest transfer from over- to under-represented regions reduces it sharply. Table~\ref{tab:summary} summarizes these features.

\begin{table}[htbp]
\caption{Summary of redistribution behavior for the four generative models (generative time direction; ``late'' $\approx t\approx0.6$--$0.75$).}
\label{tab:summary}
\centering
\color{black}
\begin{tabular}{@{}llll@{}}
\toprule
Model & KL profile & Activity $A(t)$ & Effectiveness $-G(t)$ \\
\midrule
DDPM & flat, then abrupt late collapse & time-dependent, noisy & varies along reverse trajectory \\
RF   & gradual, steepest at mid-to-late $t$ & small, slowly varying & strongly negative at $t\approx0.6$--$0.75$ \\
DTM  & gradual, steepest at mid-to-late $t$ & slowly varying & strongly negative at intermediate $t$ \\
GM   & gradual, steepest at mid-to-late $t$ & increases with $t$ & strongly negative at mid-to-late $t$ \\
\bottomrule
\end{tabular}
\end{table}

\subsection{Connection to Velocity--Score Interaction}

\begin{figure}
   \centering
    \hspace*{-1cm}
   \includegraphics[width=1.2\linewidth]{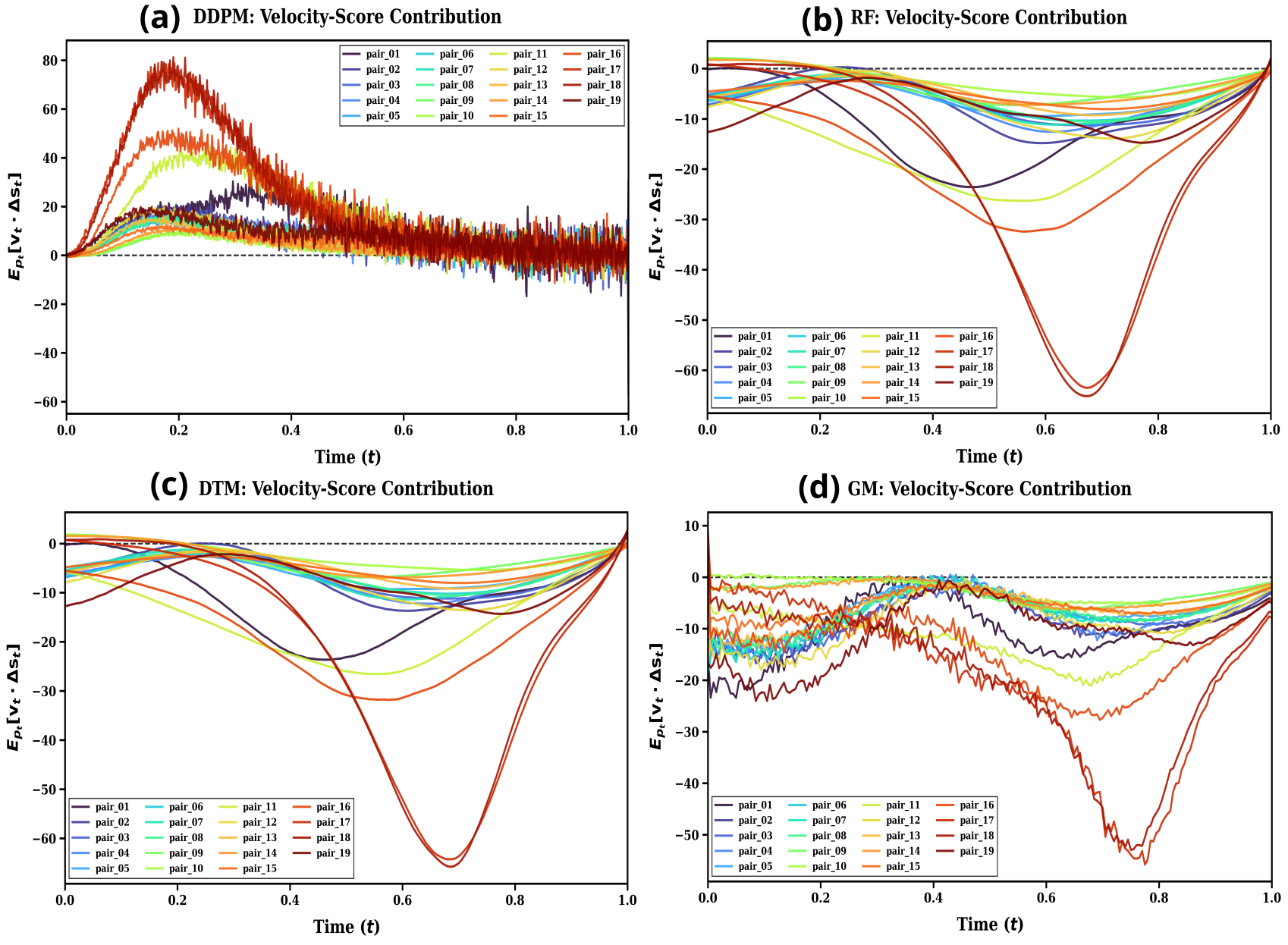}
    \caption{\textbf{Velocity--score interaction across the 19 $(\psi,\phi)$ backbone dihedral pairs of Trp-cage.}
The temporal evolution of the velocity--score interaction,
$\mathbb{E}_{p_t}[\mathbf{v}_t\cdot\Delta\mathbf{s}_t]$,
is shown for all 19 dihedral pairs. Panels (a)--(d) correspond to DDPM, RF, DTM, and GM, respectively. Negative values indicate a velocity--score interaction associated with a reduction in KL divergence, whereas positive values indicate an increase. }
        \label{fig:vel_score}
\end{figure}

 The jump picture can be compared with the more familiar description of continuous transport. Substituting the continuity equation, Eq.~\eqref{eq:continuity}, into Eq.~\eqref{eq:kl_derivative} and integrating by parts (Supplementary Section~V.A) expresses the KL derivative through the marginal velocity field and the difference between the evolving and target spatial scores~\cite{LuODE,Nagesh2}:

\begin{equation}
\frac{dD_{\mathrm{KL}}(p_t\|p_{\mathrm{data}})}{dt}
=
\mathbb{E}_{p_t}\!\left[u_t(x)\cdot\Delta s_t(x)\right],
\qquad
\Delta s_t(x)=\nabla\log p_t(x)-\nabla\log p_{\mathrm{data}}(x).
\label{eq:velocity_score}
\end{equation}
A negative value means that the velocity field, on average, points towards regions where the evolving density is too low relative to the target. This velocity--score interaction (Fig.~\ref{fig:vel_score}; DDPM in generation time) is predominantly negative for all four models, with the same timing as the jump-based derivatives: late in sampling for DDPM, at $t\approx0.6$--$0.75$ for RF and DTM, and at intermediate-to-late times for GM. The two descriptions therefore agree, and they are complementary. The velocity--score form describes transport through configuration space; the jump form describes the same evolution as transfer between source and destination regions, and applies equally to models, such as GM, that do not move samples continuously.

 \subsection{Coordinate-Resolved Velocity--Score Contributions}

\begin{figure}
   \centering
    \hspace*{-1cm}
   \includegraphics[width=1.2\linewidth]{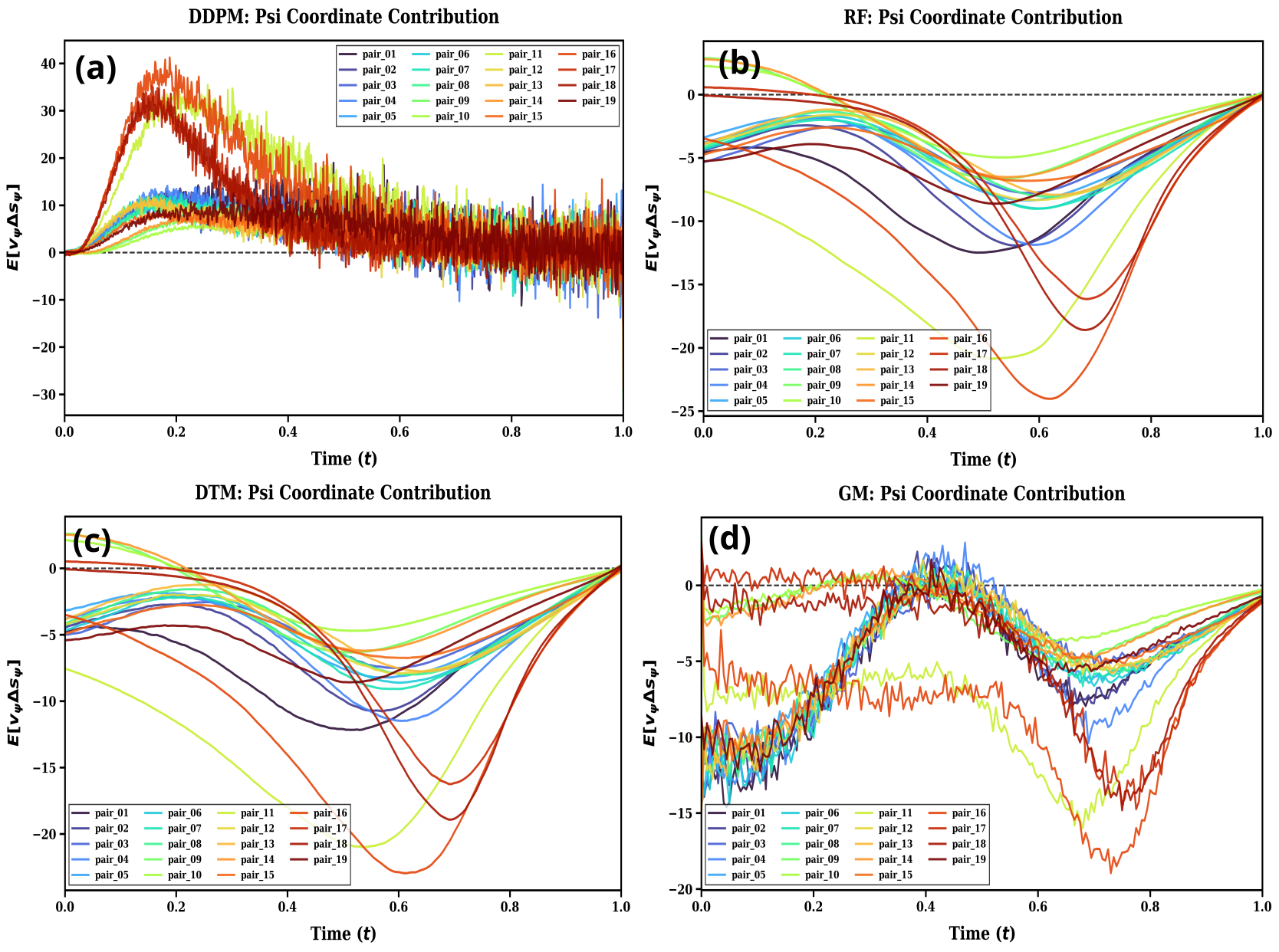}
\caption{\textbf{Coordinate-resolved $\psi$ contributions to the velocity--score interaction.}
The temporal evolution of the $\psi$-coordinate contributions to the velocity--score interaction is shown for all 19 backbone dihedral pairs of Trp-cage. Panels (a)--(d) correspond to DDPM, RF, DTM, and GM, respectively. }
        \label{fig:psi_cont}
\end{figure}

\begin{figure}
   \centering
    \hspace*{-1cm}
   \includegraphics[width=1.2\linewidth]{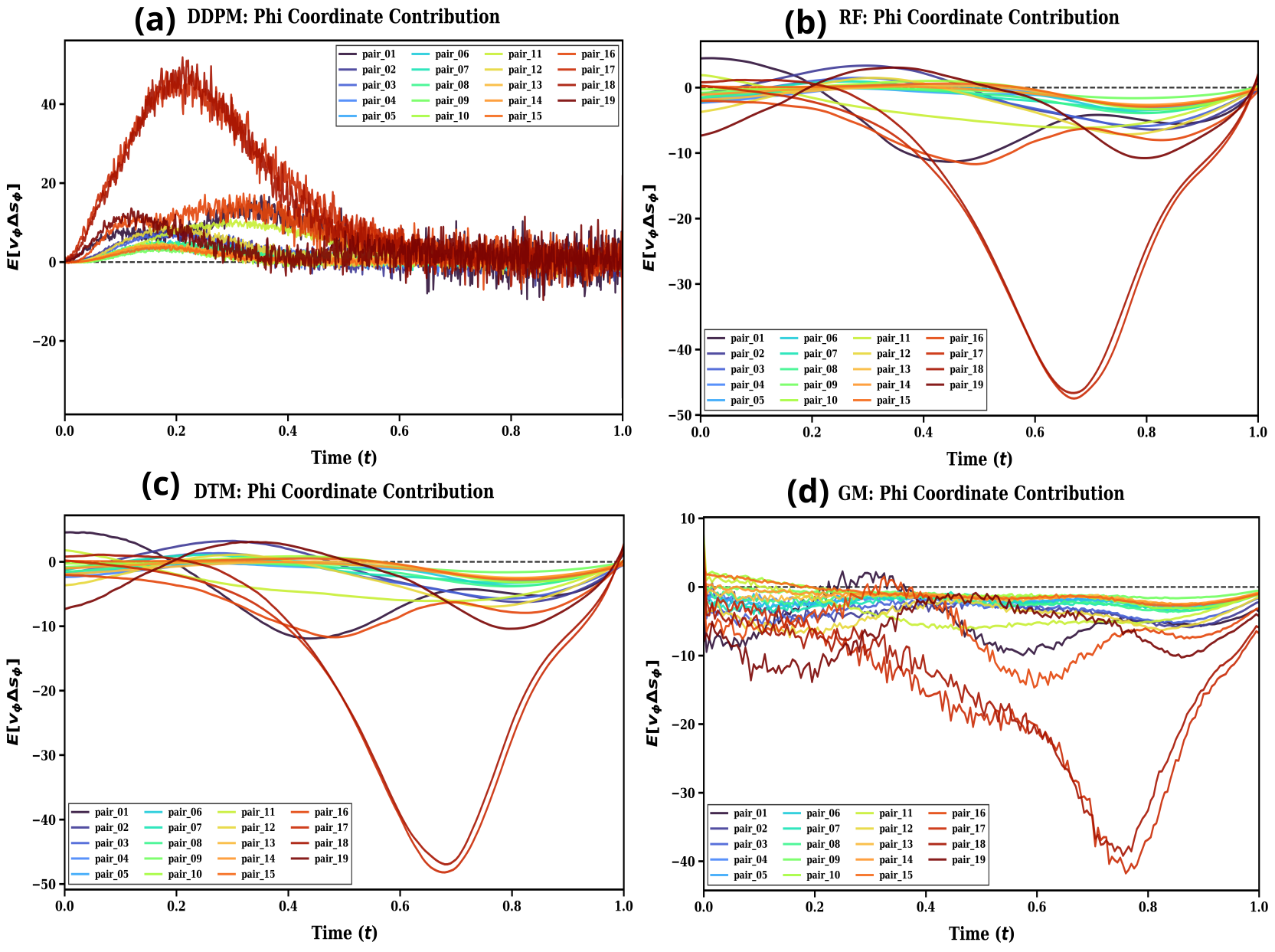}
\caption{\textbf{Coordinate-resolved $\phi$ contributions to the velocity--score interaction.}
The temporal evolution of the $\phi$-coordinate contributions to the velocity--score interaction is shown for all 19 backbone dihedral pairs of Trp-cage. Panels (a)--(d) correspond to DDPM, RF, DTM, and GM, respectively. }
        \label{fig:phi_cont}
\end{figure}

 Finally, we resolve the velocity--score interaction into contributions from the $\psi$ and $\phi$ angles of each pair (Figs.~\ref{fig:psi_cont} and \ref{fig:phi_cont}). For RF and DTM, both sets of contributions are most negative at $t\approx0.6$--$0.75$; GM shows the same trend at later times, with more oscillatory profiles, as expected for a process that evolves through discrete jumps. The contributions are far from uniform: a few dihedral pairs dominate, and selected $\phi$ angles show larger negative excursions than the corresponding $\psi$ angles. Convergence of the conformational ensemble is therefore carried by a subset of backbone degrees of freedom, which the coordinate-resolved analysis identifies directly.

 Taken together, the four models follow different routes to the same target, but in each case the KL convergence is governed by the effectiveness of redistribution, is concentrated in a limited window of sampling time, and is carried by a limited set of coordinates.
\clearpage

\section{Discussion}

Generative models are usually compared by the quality of their final samples. The analysis presented here asks a different question: how, during sampling, does each model move probability towards the target? By representing any probability path as an exact jump process, the framework answers this with two quantities that are defined in the same way for every model. Their product gives the KL convergence rate, and their separation is the main conceptual result: moving probability is not the same as moving it to the right place. A model can redistribute a large amount of probability with little effect on the KL divergence if it moves probability between regions that are equally misrepresented, whereas modest redistribution can be highly effective if it moves probability from over- to under-represented regions.

Applied to four model families, the framework shows that convergence is concentrated both in time and in configuration space. For RF, DTM and GM, most of the reduction in KL divergence occurs at intermediate-to-late times, $t\approx0.6$--$0.75$, while DDPM converges abruptly late in the reverse process; in all cases, a subset of backbone dihedrals carries most of the convergence. These observations have practical implications. Sampling steps spent where the effectiveness is close to zero contribute little to convergence, which suggests that $A(t)$ and $G(t)$ could guide the design of noise schedules, interpolation paths and adaptive step allocation, and could be used to diagnose at which stage, and in which coordinates, a trained model fails to converge. Because the two quantities depend only on marginal densities, they can be computed equally for models that have no explicit velocity field.

The jump representation complements the velocity--score description of continuous transport, with which it agrees numerically, and differs in purpose from earlier uses of jump processes in generative modelling~\cite{CampbellCTMC,DiscreteFM,GM}. There, jumps are the mechanism by which samples are generated; here, they are an exact bookkeeping of the probability flow along a given path, whatever the generative mechanism.

Several limitations should be kept in mind. First, the jump kernel used here is one of many that reproduce the same marginal path, so $A(t)$ and $G(t)$ characterize the probability path rather than the particular mechanism a model uses to follow it. Second, the analysis uses two-dimensional marginals of a 38-dimensional distribution and therefore does not capture correlations between dihedral pairs; extending it to higher-dimensional joint densities will require density estimators that scale beyond histograms. Third, all quantities are estimated from finite samples on a discrete time grid, which likely contributes to the larger fluctuations seen for DDPM. Finally, applying the analysis to other molecular systems and other data modalities will test how general the observed patterns are.

\section{Conclusions}

We have shown that the probability path of any generative model can be represented exactly as an effective jump process, and that this representation splits the KL convergence rate into how much probability is moved and how effectively it is moved. Applied to diffusion, flow, transition-matching and generator-matching models of a protein conformational ensemble, the theory shows that convergence is governed by effectiveness, is concentrated in a limited window of sampling time and is carried by a subset of coordinates. Because it needs only marginal densities, the framework offers a common, model-agnostic language for comparing generative models and for deciding where sampling effort matters.

\section{Code Availability}
The details of the implementation of the model and  scripts can be found at the following URL :\url{https://github.com/nagesh123-geek/Generative_Jump_theory}

\section{Supplementary Material}

The Supplementary Information (SI) provides additional figures and mathematical details supporting the main text.
Sections~I and II provide the mathematical framework of DTM and GM, respectively.
Sections~III, IV and V provide the computational details of the theoretical quantities computed from the sampling trajectories of the models.
Section~VI provides the reverse time interpretation of the diffusion model trajectories.

The supplementary figures are organized as follows.

\begin{description}

    \item[Fig. S1] Representative $(\psi_1,\phi_1)$ marginal distributions for Trp-cage with KL divergence across all pairs.

    \item[Fig. S2] Representative $(\psi_{10},\phi_{10})$ marginal distributions for Trp-cage.

    \item[Fig. S3] Representative $(\psi_{18},\phi_{18})$ marginal distributions for Trp-cage.

\item [Fig. S4] Evolution of the mean over sampling time for the $(\psi, \phi)$ pairs 1–5 of Trp-cage.

\item [Fig. S5] Evolution of the mean over sampling time for the $(\psi, \phi)$ pairs 6–10 of Trp-cage.

\item [Fig. S6] Evolution of the mean over sampling time for the $(\psi, \phi)$ pairs 11–15 of Trp-cage.

\item [Fig. S7] Evolution of the mean over sampling time for the $(\psi, \phi)$ pairs 16–19 of Trp-cage.

\end{description} % added: environment was not closed

\section{Acknowledgements}
We acknowledge support of the Department of Atomic Energy, Government of India, under Project Identification No. RTI 4007.

%\bibliographystyle{unsrt_rev} % revision copy of unsrt: prints new references in blue; switch back to unsrt for submission
%\nocite{*}
\bibliographystyle{unsrt}
\bibliography{references}

%\clearpage
%\includepdf[pages=-]{SI.pdf}

\end{document}